\documentclass[prb, amsmath, reprint, amssymb, aps, superscriptaddress,citeautoscript]{revtex4-2}

\usepackage[utf8]{inputenc}		
\usepackage[T1]{fontenc}        
\usepackage{xcolor}
\usepackage{graphicx}			
\usepackage{amssymb} 			
\usepackage{amsmath} 			
\usepackage{braket}
\usepackage[colorlinks=true, linkcolor=blue, citecolor=blue, urlcolor=blue]{hyperref}

\newcommand{\tagged}[3]{\sbox0{\includegraphics[#1]{#2}}\usebox0\llap{\makebox[\wd0][l]{\raisebox{\ht0}{\raisebox{-1.2em}{#3}}}}}

\newcommand{\B}{\mathbf}

\begin{document}

\title{Disorder-induced localization of exciton polarons in doped two-dimensional semiconductors}

\author{Miguel Igrejas Barbosa}
\affiliation{Institut f\"ur Theoretische Physik, Goethe-Universit\"at, 60438 Frankfurt am Main, Germany}
\author{Richard Schmidt}
\affiliation{Institute for Theoretical Physics, Heidelberg University, Philosophenweg 16, 69120 Heidelberg, Germany}
\author{Falko Pientka}
\affiliation{Institut f\"ur Theoretische Physik, Goethe-Universit\"at, 60438 Frankfurt am Main, Germany}

\begin{abstract}
Optical excitations in doped two-dimensional semiconductors are governed by the interplay between interactions with charge carriers and localization by disorder. Here, we develop a variational approach that incorporates both effects by mapping static point-like impurities onto a Bose-Einstein condensate of infinitely heavy bosons. We find that the resulting excitation spectrum is controlled by the competition between disorder binding and trion formation, giving rise to a low-energy disorder-localized polaron state, substantial broadening of the attractive polaron at intermediate doping, and enhanced effective mass renormalization. Finally, we show how decay into the localized state suppresses exciton diffusion at high carrier densities, providing a direct signature for time-resolved photoluminescence experiments.
\end{abstract}

\maketitle

The quantum impurity problem, which addresses how a mobile particle is dressed by a surrounding many-body system, is central to both condensed matter and ultracold atomic physics \cite{Massignan_RPP2014}. In ultracold gases, the canonical realization is the Fermi polaron, where an impurity immersed in a degenerate Fermi sea dresses itself with particle-hole excitations to form attractive and repulsive quasiparticle branches \cite{Chevy_PhysRevA.74.063628,Chevy_Mora_PhysRevLett.104.230402,Schmidt_2D_Pol_PhysRevA.85.021602}. Over the past decade, atomically thin two-dimensional (2D) semiconductors, particularly transition-metal dichalcogenide (TMD) monolayers, have emerged as a solid-state realization of the same physics \cite{Sidler_NatPhys2017,Efimkin,Glazov_JCP2020,Rana_PhysRevB.102.085304,Fey_PhysRevB.101.195417}. Here, optically excited excitons act as mobile impurities interacting with a gate-tunable Fermi sea of itinerant electrons or holes. While interactions in cold atoms are tuned via a Feshbach resonance, in 2D semiconductors the many-body dressing is controlled continuously in situ by varying the carrier density relative to the trion binding energy.

In clean TMD monolayers, Fermi-polaron formation appears directly in optical absorption and photoluminescence (PL) spectra \cite{Sidler_NatPhys2017,Efimkin}. As charge carriers are added, the neutral exciton resonance blueshifts and transfers oscillator strength into the repulsive polaron branch, while an attractive polaron emerges at lower energy. In realistic devices, however, excitons rarely move through a translationally invariant medium. In two dimensions, even weak static disorder localizes single-particle states \cite{Abrahams_PRL1979}.
In TMD monolayers, intrinsic defects and substrate charge inhomogeneities can broaden optical linewidths \cite{Moody_NatCommun2015,Cadiz_PRX2017} and suppress exciton diffusion \cite{Kulig_PRL2018,Zipfel_PhysRevB.101.115430}. Furthermore, point impurities trap excitons into localized states that often dominate low-temperature PL spectra \cite{Srivastava_NatNano2015,He_NatNano2015,Klein_NatCommun2019}.

Understanding the competition between fermionic dressing and static disorder is therefore essential for interpreting optical and transport measurements in doped 2D semiconductors. At low impurity concentrations, localized exciton states carry negligible oscillator strength and remain nearly invisible in absorption. Because they often lie lowest in energy, photoexcited polarons relax into these localized states before radiating, so disorder-bound excitons dominate low-temperature emission \cite{Godde_PRB2016}. Moreover, varying the carrier density shifts the polaron energy relative to these impurity levels, which alters their hybridization as well as the polaron effective mass and mobility.

In this work, we study this competition by mapping quenched point-like disorder onto a Bose-Einstein condensate (BEC) of infinitely heavy bosons within a generalized Chevy variational ansatz. This mapping connects disordered exciton-polarons to mobile impurities in ultracold Bose-Fermi mixtures \cite{Rath_PhysRevA.88.053632,Christensen_PRL2015,Fritsche_PhysRevA.103.053314,vonMilczewski_PhysRevA.105.013317}. Solving the resulting equations of motion yields a coupled diagrammatic framework that treats fermionic dressing and single-site disorder binding on equal footing. 
Using this approach, we compute the optical spectral function from weak to strong disorder binding. Hybridization with localized states renormalizes the polaron mass and broadens the attractive polaron, and decay into the localized state slows exciton diffusion.

The remainder of this paper is organized as follows. In Sec.~\ref{sec:model}, we introduce the microscopic model, formulate the generalized Chevy variational ansatz, and derive the coupled self-energy equations. In Sec.~\ref{sec:results}, we present our numerical spectral functions at zero and finite momentum. Finally, we discuss experimental realizations in van der Waals heterostructures and broader implications in Sec.~\ref{sec:discussion}.

\begin{figure}
    \centering
     \includegraphics[width=0.48\textwidth]{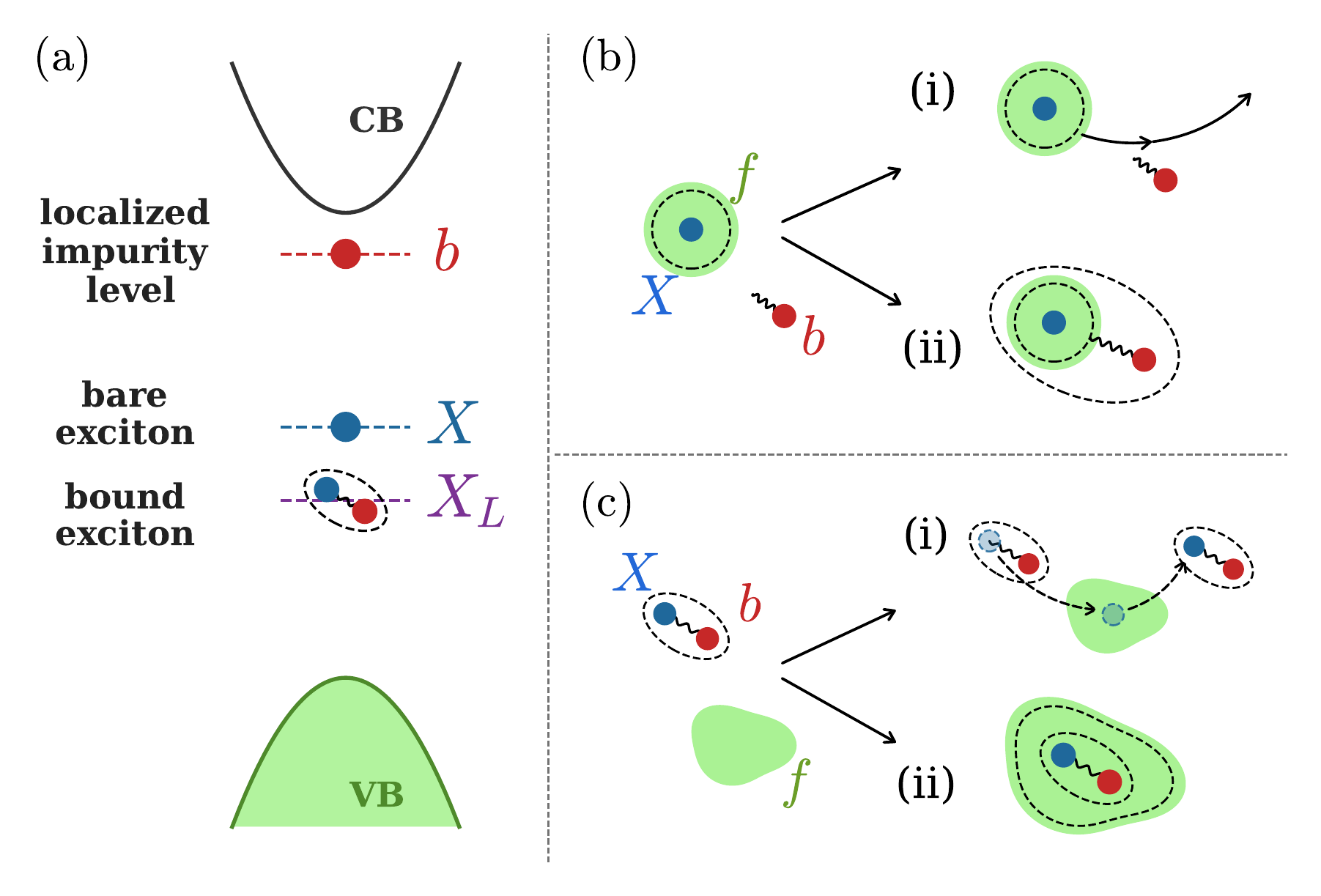}
    \caption{(a) Energy-level schematic of a 2D semiconductor without free charge carriers hosting a localized impurity level ($b$, red), a bare exciton resonance ($X$, blue), and a disorder-bound exciton state ($X_L$) inside the band gap between the filled valence band (VB) and the empty conduction band (CB). (b,c) Competing interactions of the exciton with disorder sites and fermions ($f$, green). (b) An exciton-polaron interacting with a static impurity can either (i) scatter off the impurity or (ii) bind to it into a localized polaron state. (c) Conversely, an impurity-bound exciton interacting with the Fermi sea can either (i) undergo fermion-assisted hopping between impurity sites or (ii) form a locally dressed bound state.}
    \label{cartoons}
\end{figure}

\section{Solution of the variational problem}\label{sec:model}

\subsection{Variational wavefunction}

We consider a two-dimensional system of excitons $X_\B k$ coupled to fermions $c_\B k$ (electrons or holes) and static disorder, described by the Hamiltonian
\begin{align}
    H =& \sum_\B k \epsilon_\B k^e c^\dag_\B k c_\B k + \sum_\B k \epsilon_\B k^X X^\dag_\B k X_\B k
    \notag\\
    &+ \frac{g}{A}\sum_{\B k,\B k^\prime,\B q} X^\dag_{\B k+\B q}X_\B k c^\dag_{\B k^\prime-\B q}c_{\B k^\prime} + H_{\rm dis},
\end{align}
where $\epsilon_\B k^{X/e} = k^2/2m_{X/e}$ are the bare excitonic and fermionic dispersions and $A$ is the system area. We model the fermion-exciton interaction as a contact potential of strength $g$, which is a good approximation in the limit of tightly bound excitons \cite{Efimkin,Fey_PhysRevB.101.195417}.

To model static point-like disorder, we couple the excitons to a BEC of infinitely heavy bosons $b_\B l$ \cite{Rose_PRA2022}. Because infinitely heavy bosons cannot recoil, they act as frozen, randomly distributed scatterers. Starting from a contact interaction between excitons and bosons and condensing the $\B l = 0$ mode ($b_0 \to \sqrt{A n_D}$), we obtain the disorder Hamiltonian
\begin{align} 
    H_{\rm dis}=& V n_D\sum_\B k X^\dag_\B k X_\B k 
+ V \sqrt{\frac{n_D}{A}}\sum_{\B k,\B l} X^\dag_{\B k+\B l}X_\B k (b^\dag_{-\B l}+b_\B l) 
\notag\\
    &+ \frac{V}{A}\sum_{\B l,\B l^\prime,\B k}b^\dag_{\B l+\B l^\prime}b_\B l X^\dag_{\B k-\B l^\prime}X_{\B k},
\end{align}
where $V$ is the contact interaction strength with the disorder sites, $n_D$ is the disorder concentration, and the boson sums run over finite momenta ($|\B l| > 0$). Evaluating expectation values in the vacuum of finite-momentum bosons automatically performs the disorder average, reproducing the standard impurity-averaged perturbation series \cite{Rose_PRA2022}.

To solve this model, we use a variational ansatz for a single exciton of momentum $\B p$:
\begin{align}
    \ket{\psi_\B p} &= \lambda_\B p X^\dag_\B p \ket{\mathrm{FS}} + \sum_{\B k,\B q}\alpha_{\B k,\B q}^\B p X^\dag_{\B p+\B q-\B k}c^\dag_\B k c_\B q\ket{\mathrm{FS}}
   \notag \\
    &\quad+ \sum_\B l \beta_\B l^\B p X^\dag_{\B p-\B l} b^\dag_\B l \ket{\mathrm{FS}}
 \notag   \\
    &\quad+ \sum_{\B l,\B k,\B q} \gamma_{\B l,\B k,\B q}^\B p X^\dag_{\B p+\B q-\B k-\B l} c^\dag_\B k c_\B q b^\dag_\B l \ket{\mathrm{FS}},
\label{vwf_p=0}
\end{align}
where $\ket{\mathrm{FS}}$ denotes the unperturbed Fermi sea and the vacuum of excitons and finite-momentum bosons. Throughout the paper, we adopt the convention $\lvert \B k\rvert>k_F$, $\lvert \B q\rvert<k_F$, and $\lvert\B l\rvert > 0$.

We can understand the structure of Eq.~(\ref{vwf_p=0}) by considering its terms separately. The first two terms form the standard Chevy wavefunction for a Fermi polaron \cite{Chevy_PhysRevA.74.063628}, describing an exciton dressed by a single particle-hole excitation.
Although an exact polaron state involves multiple particle-hole pairs, this single-pair ansatz shows close agreement with more sophisticated many-body approaches, including diagrammatic Monte Carlo \cite{Prokofiev_PRB2008,Vlietinck_PhysRevB.89.085119,Kroiss_PhysRevLett.112.180401}, multi-particle-hole variational expansions \cite{Combescot_PRL2008,Parish_PhysRevA.87.033616}, and functional renormalization group studies \cite{Schmidt_PRA2011}.
Diagrammatically, the Chevy ansatz corresponds to an exciton Green's function
\begin{equation}
   \mathcal{G}(\omega,\B p)^{-1} = G(\omega,\B p)^{-1} - \Sigma^0_\mathrm{int}(\omega,\B p),
   \label{G_int_dressed}
\end{equation}
where the bare exciton Green's function (with $\omega$ measured relative to the unperturbed Fermi sea energy) is
\begin{align}
     G(\omega,\B p)^{-1} &= \omega - \epsilon_{\B p}^X, \label{G_bare_ex}
\end{align}
and the interaction self-energy is
\begin{align}
    \Sigma^0_\mathrm{int}(\omega,\B p) &= \frac{1}{A}\sum_\B q T_\mathrm{int}(\omega+\epsilon_\B q^e, \B p+\B q),
    \label{Sig_int_0}
\end{align}
with the $T$-matrix evaluated in the non-self-consistent ladder approximation:
\begin{align}
    T_\mathrm{int}(\omega +\epsilon_\B q^e, \B p+\B q)^{-1} &= g^{-1} - \frac{1}{A}\sum_\B k G_{\B k,\B q}(\omega,\B p). \label{T_int}
\end{align}
Here $G_{\B k,\B q}(\omega,\B p)=G(\omega_{\B k,\B q},\B p+\B q-\B k)$, with $\omega_{\B k,\B q} = \omega + \epsilon^e_\B q - \epsilon^e_\B k$, is the bare exciton Green's function at the shifted frequency and momentum.

After renormalizing $g$ in terms of the trion binding energy $E_T$, the momentum sum in Eq.~(\ref{T_int}) can be evaluated in closed form in two dimensions \cite{Schmidt_2D_Pol_PhysRevA.85.021602,Efimkin},
\begin{align}
    T_\mathrm{int}(z,\B p+\B q)^{-1} =& -\frac{\alpha m_e}{2\pi}\log\!\Biggl\{\frac{1}{2E_T}\Biggl[-z-(1-2\alpha)\,\epsilon^X_{\B p+\B q}
    \notag\\
    &+\frac{\varepsilon_F}{\alpha}+\sqrt{(z-E_+)(z-E_-)}\;\Biggr]\Biggr\},
\end{align}
with $E_\pm=\varepsilon_F+(|\B p+\B q|\pm k_F)^2/2m_X$, $z=\omega+\epsilon^e_\B q$, $\varepsilon_F=k_F^2/2m_e$ and $\alpha=m_X/(m_X+m_e)$, and the branch of the square root chosen such that it approaches $\epsilon^X_{\B p+\B q}+\varepsilon_F/\alpha-z$ for $|z|\to\infty$.

If we instead keep only the first and third terms of Eq.~(\ref{vwf_p=0}) by setting $\alpha_{\B k,\B q}^\B p=\gamma_{\B l,\B k,\B q}^\B p=0$, we neglect particle-hole excitations of the Fermi sea and isolate the effect of static disorder on the exciton. As shown below, this limit is equivalent to an exciton dressed by the disorder self-energy
\begin{align}
    \Sigma^0_\mathrm{dis}(\omega) &= n_D T_\mathrm{dis}(\omega), \label{sig_dis_0}
\end{align}
with the disorder $T$-matrix
\begin{align}
    T_\mathrm{dis}(\omega)^{-1} = V^{-1} - \frac{1}{A} \sum_{\B l'} G(\omega,\B l').
\end{align}
This expression coincides with the impurity-averaged result to first order in the disorder concentration $n_D$, in which the full Born series of repeated scattering off a single impurity is summed to all orders in $V$ \cite{Bruus_Flensberg2004}. The self-energy is momentum independent because of the short-range disorder potential. Evaluating the momentum sum in 2D gives
\begin{align}
T_{\mathrm{dis}}(\omega) &= -\frac{2\pi}{m_X}[\log\left(-\omega/E_L \right)]^{-1}, \label{tmatrixdis}
\end{align}
which has a pole at $\omega=-E_L$, the binding energy of a disorder-localized exciton.

Finally, the last term in Eq.~(\ref{vwf_p=0}), parameterized by $\gamma_{\B l,\B k,\B q}^\B p$, accounts for the simultaneous scattering of an exciton off both the Fermi sea and static disorder [see Figs.~\ref{cartoons}(b) and \ref{cartoons}(c)]. Physically, this mixed term captures two complementary processes that are absent when fermionic dressing and disorder are treated independently. First, in the doped regime where the bare exciton resonance is replaced by attractive and repulsive polarons, it allows a Fermi-dressed exciton-polaron to bind to an impurity site [Fig.~\ref{cartoons}(b)(ii)]. Second, starting from an exciton trapped at a disorder site, scattering with particle-hole excitations of the Fermi sea dresses the bound state locally [Fig.~\ref{cartoons}(c)(ii)] and mediates fermion-assisted hopping and hybridization with mobile polaron states [Fig.~\ref{cartoons}(c)(i)], renormalizing the bound-state energy.

\subsection{Equations of motion}

\begin{figure*}
    \centering
    \includegraphics[width=\textwidth]{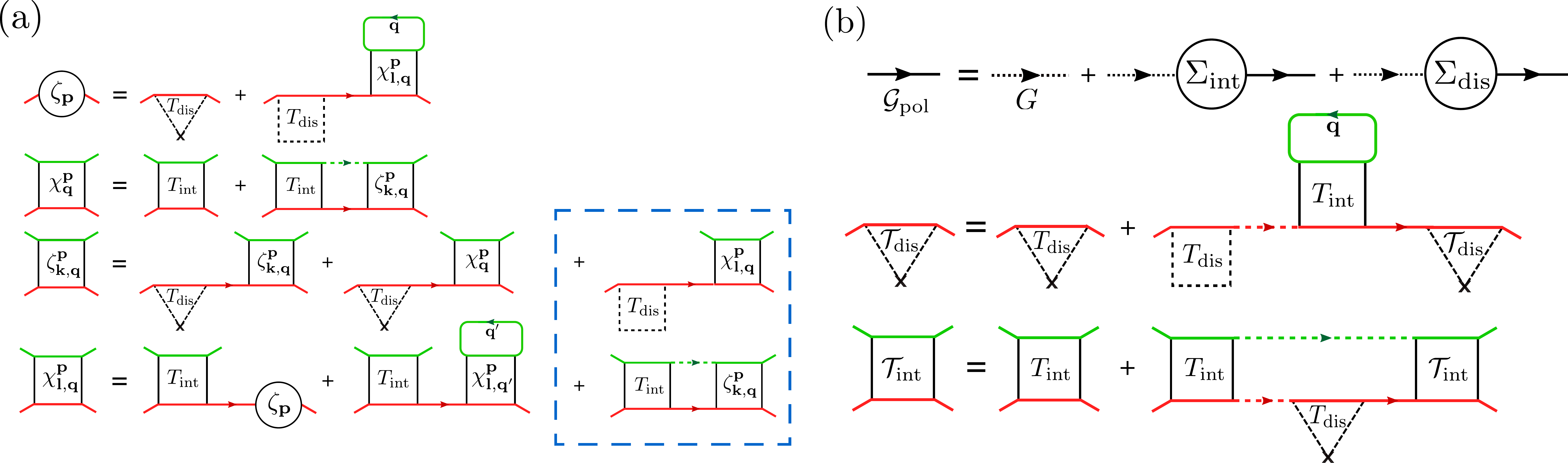}
\caption{(a) Diagrammatic representation of the coupled equations of motion, Eqs.~(\ref{zetap})--(\ref{chiqp_3}), with summation over internal momenta implied and bare incoming exciton legs in the first two lines carrying the amplitude $\lambda_\B p$. Red (green) lines denote bare exciton (fermion) propagators, $T_{\mathrm{int}}$ boxes denote bare exciton-fermion interaction $T$-matrices, triangles with crosses denote disorder $T$-matrices weighted by the disorder concentration $n_D$, and squares denote unweighted disorder $T$-matrices $T_{\mathrm{dis}}$. The first two lines determine the disorder ($\zeta_\B p$) and interaction ($\chi^\B p_\B q$) self-energy channels, while the third and fourth lines govern the mixed vertex functions $\zeta^\B p_{\B k,\B q}$ and $\chi^\B p_{\B l,\B q}$. The dashed blue box encloses the cross-coupling diagrams neglected in the approximate solution. (b) Dressed polaron Green's function $\mathcal{G}_{\mathrm{pol}}$ (thick black line) and decoupled self-energies obtained from the approximate solution.}
    \label{fig:diag}
\end{figure*}

The equations of motion are obtained by minimizing the energy functional $\mathcal{F} = \braket{\psi_\B p|H-E_{\rm FS}-\omega|\psi_\B p}$ with respect to the variational parameters $\lambda_\B p$, $\beta^\B p_{\B l}$, $\alpha^\B p_{\B k,\B q}$, and $\gamma^\B p_{\B l,\B k,\B q}$, where $\omega$ is measured relative to the unperturbed Fermi sea energy $E_{\rm FS}=\sum_{\lvert\B q\rvert<k_F}\epsilon_\B q^e$. Redefining $\beta^\B p_\B l \rightarrow \beta^\B p_{\B l}/(An_D)^{1/2}$ and $\gamma^{\B p}_{\B l,\B k,\B q} \rightarrow \gamma^{\B p}_{\B l,\B k,\B q}/(An_D)^{1/2}$, we introduce the auxiliary functions
\begin{align}
    \chi^\B p_\B q &= \frac{g}{A} \Bigl( \lambda_\B p + \sum_\B k \alpha^\B p_{\B k,\B q} \Bigr), \label{chevy_eom}
    \\
    \zeta_\B p &= V n_D \Bigl(\lambda_\B p + \frac{1}{An_D} \sum_\B l \beta^\B p_\B l\Bigr),
    \\
    \zeta^\B p_{\B k,\B q} &= V n_D \Bigl(\alpha^\B p_{\B k,\B q} + \frac{1}{An_D} \sum_\B l \gamma^\B p_{\B l,\B k,\B q} \Bigr), \label{zetakq_p=0}
    \\
     \chi^\B p_{\B l,\B q} &= \frac{g}{A} \Bigl(\beta^\B p_\B l + \sum_\B k \gamma^\B p_{\B l,\B k,\B q} \Bigr). \label{chi_p=0}
\end{align}
Note that Eq.~(\ref{chevy_eom}) has been used by Chevy in Ref.~\onlinecite{Chevy_PhysRevA.74.063628}. With these definitions, the equations of motion take a concise form
\begin{align}
   0 &= G(\omega,\B p)^{-1} \lambda_\B p -  \zeta_\B p -\sum_\B q \chi^\B p_\B q, \label{G_pol_pole}
    \\
    0 &=G(\omega,\B p-\B l)^{-1} \beta^\B p_\B l - \zeta_\B p -  \sum_\B q \chi^\B p_{\B l,\B q},
    \label{chiplq_p=0}
    \\
   0 &= G_{\B k,\B q}(\omega,\B p)^{-1} \alpha^\B p_{\B k,\B q} -  \zeta^\B p_{\B k,\B q} - \chi^\B p_\B q, \label{alphakq_p=0}
    \\
    0 &= G_{\B k,\B q}(\omega,\B p-\B l)^{-1} \gamma^\B p_{\B l,\B k,\B q} - \zeta^\B p_{\B k,\B q} - \chi^\B p_{\B l,\B q}. \label{gammapkq_p=0}
\end{align}
We identify the solution of Eq.~(\ref{G_pol_pole}) as the pole of the full exciton Green's function dressed by interactions and disorder,
\begin{align}
    \mathcal{G}_\mathrm{pol}(\omega,\B p)^{-1} = \omega - \epsilon_\B p^X - \Sigma_\mathrm{dis}(\omega) - \Sigma_\mathrm{int}(\omega,\B p),
    \label{G_pol_pole_dr}
\end{align}
where the self-energies are given by
\begin{align}
     \Sigma_\mathrm{int}(\omega,\B p) = \lambda_\B p^{-1}\sum_\B q \chi_\B q^\B p, \qquad \Sigma_\mathrm{dis}(\omega) = \lambda_\B p^{-1}\zeta_\B p.
     \label{self_ene_coeff}
\end{align}
The remaining equations (\ref{chiplq_p=0})--(\ref{gammapkq_p=0}) allow us to express $\alpha^\B p_{\B k,\B q}$, $\beta^\B p_\B l$, and $\gamma^\B p_{\B l,\B k,\B q}$ in terms of the auxiliary functions. Substituting them into Eqs.~(\ref{chevy_eom})--(\ref{chi_p=0}), we obtain a set of self-consistency conditions for those functions
\begin{align}
    \zeta_\B p =& T_\mathrm{dis}(\omega) \Bigl( n_D\lambda_\B p + \frac{1}{A}\sum_{\B l,\B q}G(\omega,\B p-\B l) \chi^\B p_{\B l,\B q} \Bigr), \label{zetap}
    \\
    \chi^\B p_\B q =& \frac{1}{A}T_\mathrm{int}(\omega + \epsilon_\B q^e, \B p+\B q) \Bigl( \lambda_\B p + \sum_\B k G_{\B k,\B q}(\omega,\B p)\zeta^\B p_{\B k,\B q} \Bigr), \label{chi_pq}
    \\
    \zeta^\B p_{\B k,\B q} =& n_D T_\mathrm{dis}(\omega_{\B k,\B q}) G_{\B k,\B q}(\omega,\B p)\left(\zeta^\B p_{\B k,\B q} + \chi^\B p_{\B q} \right)
    \notag\\
    &+ T_\mathrm{dis}(\omega_{\B k,\B q})  \frac{1}{A}\sum_\B l G_{\B k,\B q}(\omega,\B p-\B l) \chi^\B p_{\B l,\B q},
    \label{zetakq_3}
    \\
    \chi^\B p_{\B l,\B q} =& \frac{1}{A}T_\mathrm{int}(\omega + \epsilon_\B q^e, \B p+\B q - \B l)G(\omega,\B p-\B l)\Bigl(\zeta_\B p+\sum_{\B q^\prime}\chi^\B p_{\B l,\B q^\prime}\Bigr)\notag
    \\
    & + \frac{1}{A}T_\mathrm{int}(\omega + \epsilon_\B q^e, \B p+\B q - \B l) \sum_\B k G_{\B k,\B q}(\omega,\B p-\B l) \zeta^\B p_{\B k,\B q}.
  \label{chiqp_3}
\end{align}
We can gain more physical insight from the diagrammatic representation of Eqs.~(\ref{zetap})--(\ref{chiqp_3}) shown in Fig.~\ref{fig:diag}(a). The first two lines depict $\zeta_\B p$ and $\chi^\B p_{\B q}$, which determine the disorder and interaction self-energies in Eq.~(\ref{G_pol_pole_dr}). Retaining only the first term in each of these two lines reduces the self-energies in Eq.~(\ref{self_ene_coeff}) to the bare self-energies in Eqs.~(\ref{Sig_int_0}) and (\ref{sig_dis_0}). The second term in each line introduces mixed terms governed by the coupled vertex corrections $\zeta^\B p_{\B k,\B q}$ and $\chi^\B p_{\B l,\B q}$ in the third and fourth lines of Fig.~\ref{fig:diag}(a). 
Here, $\zeta^\B p_{\B k,\B q}$ describes disorder scattering in the presence of a particle-hole excitation, while $\chi^\B p_{\B l,\B q}$ describes exciton-fermion scattering in the presence of disorder, thereby coupling the fermionic and disorder dressing channels.

\subsection{Approximate solution}

To proceed, we simplify the equations of motion by neglecting the last term in Eqs.~(\ref{zetakq_3}) and (\ref{chiqp_3}), which correspond to the diagrams enclosed by the dashed blue box in Fig.~\ref{fig:diag}(a). Diagrammatically, this neglects higher-order correlated vertex corrections in which intermediate states repeatedly alternate between disorder and particle-hole scattering, while keeping the dressing of each channel by the bare self-energy of the other. Under this approximation, Eqs.~(\ref{zetakq_3}) and (\ref{chiqp_3}) decouple into two independent sets of equations, shown in Fig.~\ref{fig:diag}(b).

Solving Eq.~(\ref{zetakq_3}) without its last term gives
\begin{align}
   \zeta^\B p_{\B k,\B q} &= \chi^\B p_\B q \Sigma^0_\mathrm{dis}(\omega_{\B k,\B q}) \mathcal{G}_{\B k,\B q}(\omega,\B p),
\end{align}
where we have defined the disorder-dressed Green's function
\begin{equation}
   \mathcal{G}_{\B k,\B q}(\omega,\B p)^{-1} = G_{\B k,\B q}(\omega,\B p)^{-1} - \Sigma^0_\mathrm{dis}(\omega_{\B k,\B q}).
   \label{G_dis_dressed}
\end{equation}
Substituting this into Eq.~(\ref{chi_pq}) yields the interaction self-energy in Eq.~(\ref{self_ene_coeff}),
\begin{align}
    \Sigma_\mathrm{int}(\omega,\B p) &= \frac{1}{A} \sum_\B q \mathcal{T}_\mathrm{int}(\omega+\epsilon_\B q^e,\B p+\B q), \label{approx_chiqp}
\end{align}
with the disorder-dressed interaction $T$-matrix defined by
\begin{align}
    \mathcal{T}_\mathrm{int}(\omega + \epsilon^e_\B q, \B p+\B q)^{-1} = g^{-1} - \frac{1}{A}\sum_\B k \mathcal{G}_{\B k,\B q}(\omega,\B p).
    \label{T_int_dressed}
\end{align}
Similarly, solving Eq.~(\ref{chiqp_3}) without its last term gives
\begin{align}
    \sum_\B q \chi^\B p_{\B l,\B q}
    &= \zeta_\B p \Sigma^0_\mathrm{int}(\omega,\B p-\B l) \mathcal{G}(\omega,\B p-\B l).
\end{align}
Inserting this result into Eq.~(\ref{zetap}) and shifting the summation variable to $\B l' = \B p - \B l$, we obtain the disorder self-energy
\begin{align}
    \Sigma_\mathrm{dis}(\omega) &= n_D \mathcal{T}_\mathrm{dis}(\omega), \label{approx_zetap}
\end{align}
where the disorder $T$-matrix dressed by interactions is given by
\begin{align}
    \mathcal{T}_\mathrm{dis}(\omega)^{-1} = V^{-1} - \frac{1}{A}\sum_{\B l'} \mathcal{G}(\omega,\B l').
    \label{T_dis_dressed}
\end{align}

\section{Excitation spectrum}\label{sec:results}

We now examine how the competing dressing by fermions and disorder modifies the optical excitation spectrum. To this end, we calculate the polaron spectral function $A_\mathrm{pol}(\omega,\B p) = -(1/\pi)\mathrm{Im}\bigl[ \mathcal{G}_\mathrm{pol}(\omega,\B p)\bigr]$ from Eq.~(\ref{G_pol_pole_dr}) by numerically evaluating Eqs.~(\ref{approx_chiqp}) and (\ref{approx_zetap}). We choose a mass ratio $m_X/m_e = 2$.

\begin{figure}
\tagged{width=0.47\textwidth}{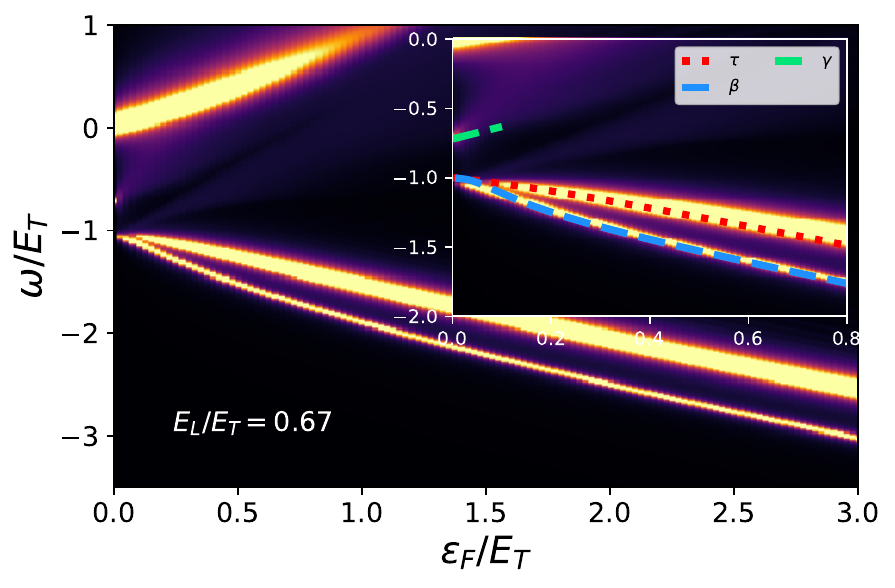}{(a)}
\\
\tagged{width=0.47\textwidth}{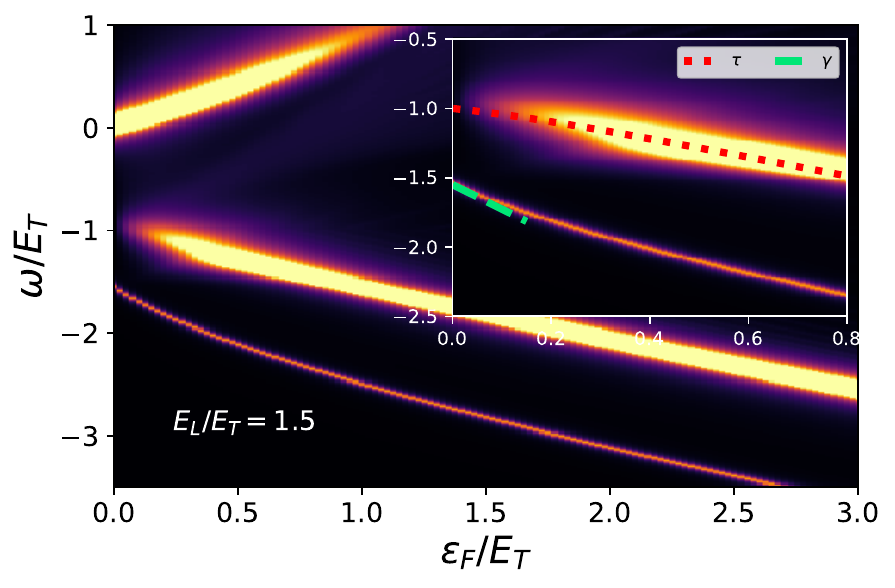}{(b)}
    \caption{Polaron spectral function $A_\mathrm{pol}(\omega,0)$  as a function of Fermi energy $\varepsilon_F/E_T$ at disorder concentration $\varepsilon_D= 2\pi n_D / m_X = 0.05 E_T$ for (a) $E_L/E_T = 0.67$ and (b) $E_L/E_T = 1.5$. Insets: Zoom-in on the low-density region alongside the analytical estimates for the attractive polaron ($\tau$, red dotted line) and the disorder-induced $\gamma$ (green dashed line) and $\beta$ (blue dashed line) branches given in App.~\ref{app:poles}.}
    \label{spectral_function_analytic_trends}
\end{figure}

\subsection{Numerical Results}

Figure~\ref{spectral_function_analytic_trends} shows the polaron spectral function at $\B p=0$ for different ratios of the binding energies $E_L/E_T$ as a function of fermion density $\sim \varepsilon_F$.
In both plots, we identify the repulsive polaron, a broad resonance at positive energies, and the attractive polaron, a sharper feature starting at $\omega = -E_T$ at low densities and then shifting to lower energies. In between the two resonances there is a broad particle-hole continuum, whose energy range increases with density. All of these features are generic characteristics of mobile impurities in a Fermi gas \cite{Massignan_RPP2014,Schmidt_2D_Pol_PhysRevA.85.021602,Sidler_NatPhys2017}.

Including disorder in our ansatz leads to new spectral features.
While the disorder concentration mainly affects the spectral weight of the new features, the disorder potential governs their position.
Importantly, the spectrum depends qualitatively on whether disorder or trion binding dominates.
In the regime of a shallow disorder potential, $E_L/E_T < 1$ [Fig.~\ref{spectral_function_analytic_trends}(a)], two new spectral lines emerge. Above the attractive polaron energy, a faint blueshifting pole ($\gamma$-pole) 
appears and merges into the repulsive polaron as the fermion density increases. Below the attractive polaron energy, a second pole ($\beta$-pole) splits off from the attractive polaron branch ($\tau$-pole). At low Fermi densities, these poles lie at $\omega_\gamma \approx -E_L - \varepsilon_D$ and $\omega_\beta \approx -E_T - \varepsilon_D$, where $\varepsilon_D = 2\pi n_D / m_X$ is a disorder mean-field shift. Both features become more pronounced with increasing disorder concentration $n_D$.

In contrast, for a strong disorder potential $E_L/E_T > 1$ [Fig.~\ref{spectral_function_analytic_trends}(b)], only one new spectral line emerges. At low densities, this excitation appears at $\omega \approx -E_L - \varepsilon_D$ and we associate it with the $\gamma$-pole. Note, however, that its energy $\omega_\gamma$ now decreases with increasing fermion density and it remains well below the attractive polaron resonance for all densities. In this regime there is no additional resonance between the attractive and repulsive polaron branch. We also observe a broadening of the attractive polaron over an intermediate range of fermion densities.

The difference in the number of poles in the two regimes shown in Fig.~\ref{spectral_function_analytic_trends}(a) and (b) can be understood by comparing the two limiting cases of the fermion density. At zero doping ($\varepsilon_F \rightarrow 0$), the spectrum exhibits two bare resonances, namely, the free exciton at $\omega = 0$ and the disorder-bound exciton at $\omega = -E_L- \varepsilon_D$. At high doping ($\varepsilon_F \rightarrow \infty$), we also expect two low-energy dressed branches, an attractive polaron and a disorder-bound polaron at slightly lower energies. For $E_L/E_T < 1$, the disorder-induced $\gamma$-pole lies above the polaron at $-E_T$ and blueshifts into the repulsive polaron at high doping. This blueshift can be attributed to level repulsion with the attractive polaron, which pushes out a lower branch ($\beta$-pole) so that two dressed states persist below the continuum. By contrast, for $E_L/E_T > 1$, the disorder branch already lies below $-E_T$ at $\varepsilon_F = 0$ and never crosses the attractive polaron.

\begin{figure}
    \centering
\tagged{width=0.47\textwidth}{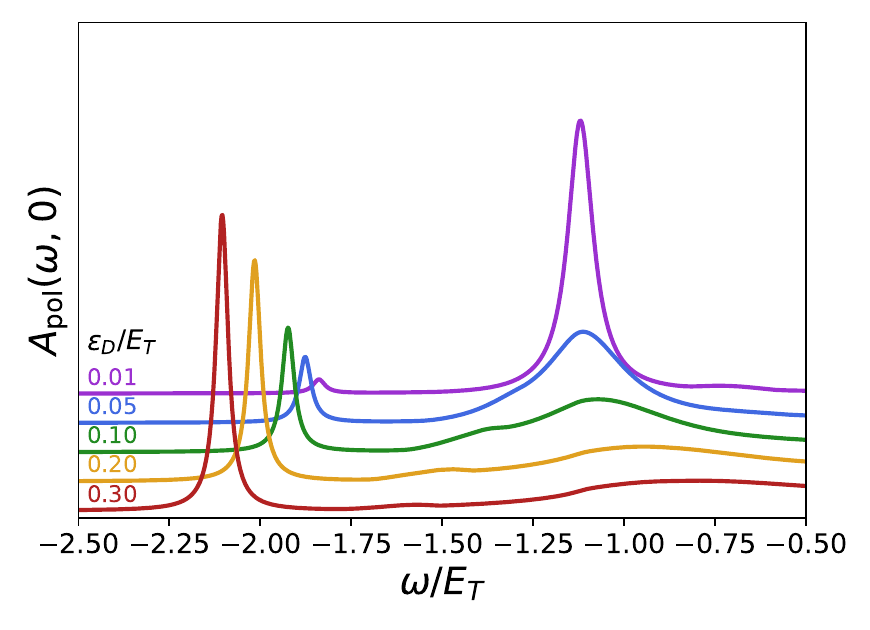}{(a)}
\\
\tagged{width=0.47\textwidth}{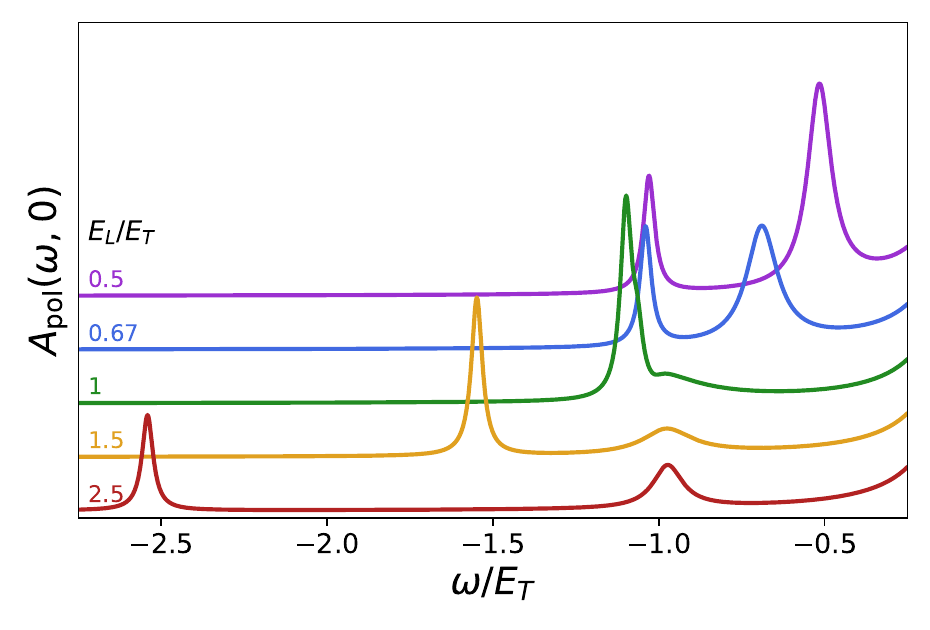}{(b)}
    \caption{Line cuts of the polaron spectral function $A_\mathrm{pol}(\omega,0)$, shifted vertically for visibility. (a) Dependence on the disorder concentration $n_D\propto \varepsilon_D $ (increasing from top to bottom) for $E_L/E_T=1.5$ and $\varepsilon_F/E_T=0.25$. The spectral weight of the localized exciton state and the broadening of the Fermi polaron increase with increasing disorder concentration. (b) Dependence on the binding energy ratio $E_L/E_T$ (increasing from top to bottom) for  $\varepsilon_D/E_T=0.03$ and $\varepsilon_F/E_T=0.01$. The Fermi polaron broadens and later sharpens again for $E_L>E_T$ as the localized exciton state moves to lower energies below the attractive polaron.}
    \label{exi_ni_dependence}
\end{figure}

To explore the interplay of the low-energy excitations, we plot the spectral function at fixed nonzero density and $E_L/E_T=1.5$ for different disorder concentrations in Fig.~\ref{exi_ni_dependence}(a). At the lowest concentration (purple curve), the attractive polaron is marked by a sharp resonance at $\omega/E_T\simeq -1.15$ and a small feature at $\omega/E_T\simeq -1.8$ indicates a weak disorder-bound polaron. As the disorder concentration is increased, the disorder-bound polaron grows into a prominent, sharp peak. The attractive polaron resonance, by contrast, broadens significantly and loses spectral weight. The localized exciton moves to lower energies in accordance with the growing mean-field shift $\varepsilon_D$.

The broadening of the polaron can be interpreted as a growing instability due to decay into the lower-lying localized state. Such a decay process is limited, on the one hand, by the disorder concentration, which controls the transition matrix element, and on the other hand, by the available phase space for scattering. This can be seen in Fig.~\ref{spectral_function_analytic_trends}(b), where the broadening of the attractive polaron is particularly pronounced at $\varepsilon_F/E_T\lesssim 0.25$. In this density range, the attractive polaron crosses a continuum of excitations that lies above the localized state. This continuum is similar to the trion-hole continuum above the attractive polaron, although the former has a much lower spectral weight limited by disorder concentration and is therefore invisible in the color scale used in the plot.
We conclude that the presence of disorder states, even if they are not visible in absorption due to a small concentration, can lead to a broadening of the polaron resonance in an intermediate range of densities.

The broadening only occurs if the localized exciton actually has a lower energy. In Fig.~\ref{exi_ni_dependence}(b) we show the spectral function for different strengths of the disorder potential. For weak disorder ($E_L<E_T$, purple line) the localized state has a higher energy and the polaron is stable. As the disorder potential becomes stronger, the energy of the disorder state decreases. When the disorder state crosses the attractive polaron branch, the polaron immediately becomes unstable and broadens dramatically (green curve). Interestingly, as the potential gets even stronger, the disorder state loses spectral weight as it moves further away from the exciton energy. Because of the diminished spectral weight of the lowest-energy state, decay processes of the attractive polaron are suppressed and the latter slightly sharpens again (red curve).

\begin{figure}
    \centering
    \tagged{width=0.47\textwidth}{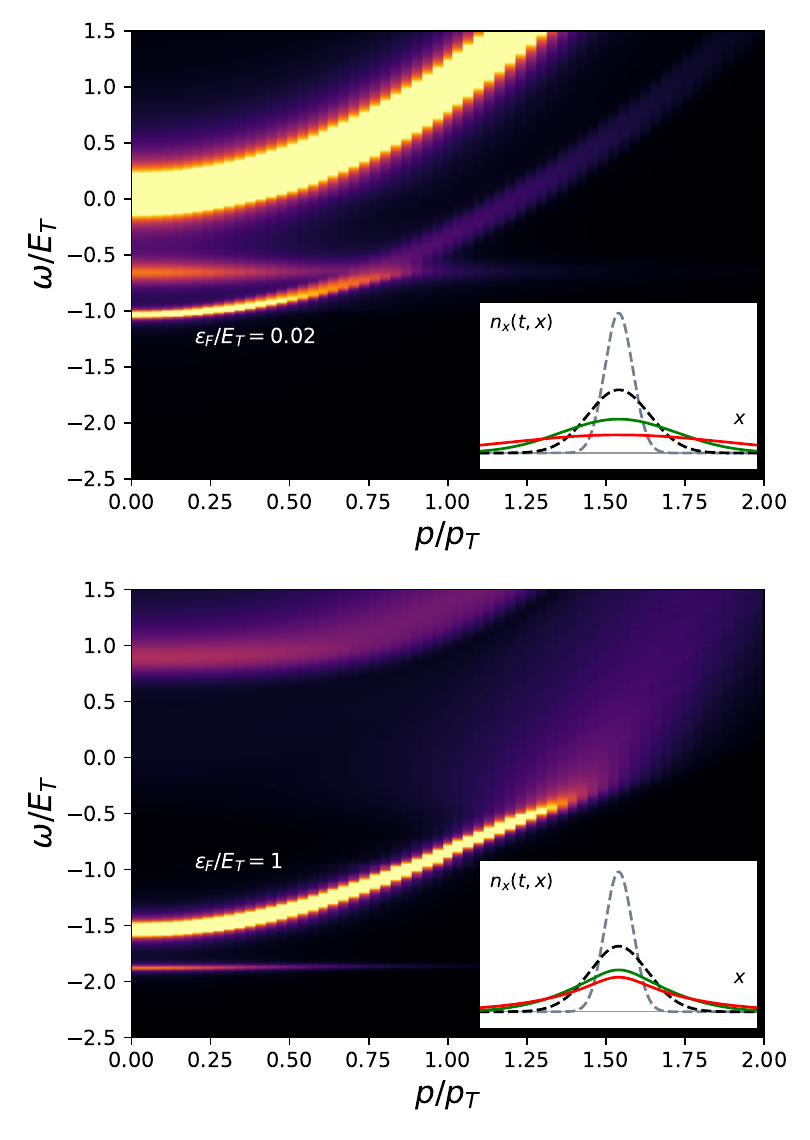}{(a)}\llap{\makebox[\wd0][l]{\raisebox{0.47\ht0}{(b)}}}
    \caption{Momentum-resolved polaron spectral function $A_\mathrm{pol}(\omega,\B p)$, where $p_T=[2m_XE_T]^{1/2}$, $E_L/E_T = 0.67$, and $\varepsilon_D/E_T=0.03$, at (a) low fermion density $\varepsilon_F/E_T=0.02$ and (b) higher fermion density $\varepsilon_F/E_T=1$. Insets: Corresponding diffusion profiles at times $t \Gamma =0,\,0.1,\,0.4,\,1.5$ (top to bottom), with $\Gamma$ the decay rate used in panel (b).}
    \label{momentum_spectral_function_diffusion}
\end{figure}

In order to elucidate the effect of the competition between fermionic and disorder dressing on the mobility of the exciton, we plot the momentum dependence of the spectral function $A_\mathrm{pol}(\omega,\B p)$ in Fig.~\ref{momentum_spectral_function_diffusion}. Panel (a) shows the regime of weak disorder scattering, $E_L/E_T < 1$, and low fermion density, where the lowest resonance is the finite-mass attractive polaron. The polaron energy increases with momentum until it hybridizes with the higher-energy localized state, where the effective mass increases strongly. Hence, we indeed find a stronger mass renormalization due to the interference of exciton scattering by fermions and disorder sites.
At higher densities, the localized exciton becomes the lowest-energy state as illustrated by Fig.~\ref{momentum_spectral_function_diffusion}(b). Because of decay processes, the spectral peak of the attractive polaron becomes broader at any momentum. For sufficiently high momenta, the attractive branch enters the particle-hole continuum and completely disappears. 

The different relative positions of the localized and mobile excitations have important consequences for the time evolution. 
Consider a photoluminescence experiment, where the attractive polaron is excited by a laser and the radiative decay intensity (proportional to the exciton density) is subsequently observed. At high densities the attractive polaron can decay into a localized state with much lower mobility, which is not possible at lower densities. To illustrate this behavior, we calculate the time evolution of the spatial distribution of excitons $n_X(t,\B r) = n_{\rm pol}(t,\B r) + n_L(t,\B r)$, where $n_{\rm pol}(t,\B r)$ and $n_{L}(t,\B r)$ are the occupations of the mobile exciton-polaron and localized-exciton states, respectively. We assume an initial spatial profile of only polarons
and then solve the coupled diffusion equations
\begin{align}
    \partial_t n_{\rm pol}(t,\B r) &= D_{\rm pol} \nabla^2 n_{\rm pol}(t,\B r) - \Gamma n_{\rm pol}(t,\B r),
    \\
    \partial_t n_{L}(t,\B r) &= D_{L} \nabla^2 n_{L}(t,\B r) + \Gamma n_{\rm pol}(t,\B r),
\end{align}
where $\Gamma$ is the decay rate from the mobile polaron to the localized state ($L$), and $D_L$ and $D_\mathrm{pol}$ are the corresponding diffusion constants (we do not explicitly include the radiative decay, as this simply reduces the overall density, but does not affect the spatial profile, if the recombination rates for localized and mobile excitons are identical). We choose $D_L=0$ and an initial Gaussian profile of width $\sigma_0$. Measuring length in units of $\sqrt{D_\mathrm{pol}/\Gamma}$ and time in units of $1/\Gamma$, the profiles then depend only on $\sigma_0=0.23$; at low densities, where the polaron is the ground state, we set $\Gamma=0$.

The time evolution of the excitation profile along one spatial dimension is shown in the insets of Fig.~\ref{momentum_spectral_function_diffusion} for the two cases of small and large densities. We see an initial broadening in both cases. In the case of large densities, however, the diffusion stops at later times (green and red curves), when all the polarons have decayed into the lower-energy localized states. In contrast, the diffusion continues at low densities, where the polaron is the ground state.

\subsection{Low-Density Approximation}

To gain analytical insight into the low-doping regime ($\varepsilon_F/E_T \ll 1$), we evaluate the dressed self-energies in Eqs.~(\ref{approx_chiqp}) and (\ref{approx_zetap}) at $\B p = 0$ (see App.~\ref{app:poles}). For $\varepsilon_F \ll E_T$ the bare interaction self-energy reduces to the vacuum two-body $T$-matrix weighted with the fermion density, $\Sigma^0_\mathrm{int} = n_F T_\mathrm{int}$ with $n_F = m_e\varepsilon_F/2\pi$, while the bare disorder $T$-matrix is independent of density. In this limit both dressed $T$-matrices, $\mathcal T^{-1}=T^{-1}-I$ (with $I$ the difference between the dressed and bare loop sums), are dominated by a single logarithm, and the loop integrals $I_\mathrm{dis}$ and $I_\mathrm{int}$ take the same dimensionless form with $(E_T,\varepsilon_F/\alpha)$ and $(E_L,\varepsilon_D)$ exchanged. This gives
\begin{align}
    \Sigma_\mathrm{dis}(\omega) &= -\varepsilon_D \left[\log\frac{-\omega}{E_L} + J\!\left(\frac{\omega}{E_T},\frac{\varepsilon_F}{\alpha E_T}\right)\right]^{-1},
\label{Sigma_dis_lowdensity}    \\
    \Sigma_\mathrm{int}(\omega,0) &= -\frac{\varepsilon_F}{\alpha}\left[\log\frac{-\omega}{E_T} + J\!\left(\frac{\omega}{E_L},\frac{\varepsilon_D}{E_L}\right)\right]^{-1},
    \label{Sigma_int_lowdensity}
\end{align}
where $J(\nu,\varepsilon)$ is a one-dimensional integral that is real and $O(\varepsilon)$ for $\nu<-1$ and has a resonant part for $-1<\nu<0$ (see App.~\ref{app:poles}). The poles of the polaron Green's function follow from $\omega = \Sigma_\mathrm{dis}(\omega) + \Sigma_\mathrm{int}(\omega,0)$, which we expand around the two bound-state energies. Near $\omega\simeq -E_L$ the logarithm in $\Sigma_\mathrm{dis}$ vanishes and $\Sigma_\mathrm{int}$ is smooth and of order $\varepsilon_F$. The pole is then shifted by the disorder and by the first-order term of $J$, which gives $\omega_\gamma$ below. Near $\omega\simeq -E_T$ the logarithm in $\Sigma_\mathrm{int}$ vanishes. Here the leading density dependence comes from Pauli blocking of the intermediate states $|\B k|<k_F$, which adds $\varepsilon_F/\alpha E_T$ to the logarithm and gives $\omega_\tau$. Finally, a third solution appears just below $\omega_\tau$ when the resonant part of $J$ in $\Sigma_\mathrm{dis}$ nearly cancels the logarithm in its denominator, which fixes the exponent in $\omega_\beta$.

To leading order in $\varepsilon_F$ and $\varepsilon_D$ this yields three low-energy resonances:
\begin{align}
    \omega_\gamma(\varepsilon_F) \approx & -E_L - \varepsilon_D + \varepsilon_F f(E_L/E_T),
    \\
    \omega_\tau(\varepsilon_F) \approx& -E_T - \kappa\,\varepsilon_F,
    \\
    \omega_\beta(\varepsilon_F) \approx& \;\omega_\tau(\varepsilon_F) - \frac{\alpha E_T}{2}\, e^{-x}.
\end{align}
Here, $f(y) = -y\,\mathrm{P}\!\!\int_y^\infty du\,\bigl[u-(1-\alpha)y\bigr]^{-2}/\log u$ and $\kappa = \alpha/(1-e^{-\alpha^2}) - 1/\alpha$. For $E_L/E_T < 1$, the $\tau$ and $\beta$ branches become exponentially close in the low-density limit. Their splitting is controlled by $e^{-x}$ with $x = (\alpha^2/\varepsilon_F)\bigl[E_T\log(E_T/E_L) - \varepsilon_D\bigr]$, reproducing the two closely spaced branches observed numerically in Fig.~\ref{spectral_function_analytic_trends}(a). At very low densities, however, the splitting saturates at a scale set by disorder concentration, $\omega_\tau-\omega_\beta \sim\varepsilon_D$.
For $E_L/E_T > 1$ the $\beta$ branch is absent.

\section{Conclusion}\label{sec:discussion}

\begin{figure}
    \centering
    \includegraphics[width=0.45\textwidth]{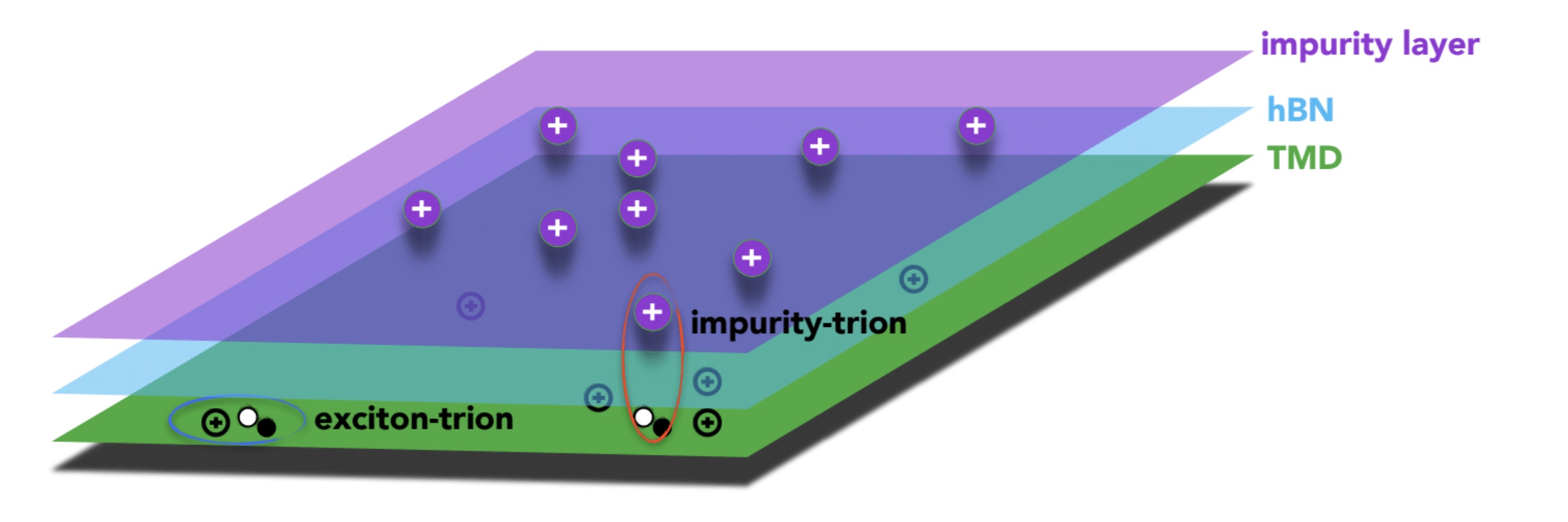}
    \caption{Alternative experimental realization in a van der Waals heterostructure: an impurity layer separated from a doped TMD monolayer by an hBN spacer allows excitons to bind either to itinerant fermions (exciton-trion) or to remote static impurities (impurity-trion), enabling independent tuning of the localization energy $E_L$.}
    \label{tmd}
\end{figure}

We have studied a two-dimensional system in which excitons interact with a Fermi sea and static point-like disorder. By mapping the disorder potential onto a condensate of infinite-mass bosons within a Chevy-type variational ansatz, we obtained coupled $T$-matrix equations that account for simultaneous fermionic dressing and disorder binding. Because this approach avoids static configuration averaging, it can be extended to finite-mass bosons such as mobile impurities in Bose-Fermi mixtures or excitons coupled to both fermions and phonons.

Our results show that the interplay between disorder and fermionic dressing produces features absent when either mechanism is treated alone.
Depending on the relative strength of the disorder and trion binding energies ($E_L/E_T$), level repulsion between the two channels pushes a disorder-localized polaron branch below the attractive polaron at finite fermion density. Furthermore, decay into this localized state can broaden the polaron resonance.

These effects are directly relevant to optical spectroscopy and transport in gated TMD monolayers containing intrinsic defects \cite{Sidler_NatPhys2017,Efimkin}. Even when weak disorder produces only faint features or slight broadening in absorption due to its small spectral weight, the lower-lying localized branch acts as an efficient relaxation channel at finite doping, governing low-temperature photoluminescence and suppressing exciton diffusion. Beyond intrinsic in-plane defects, the same regime could be realized in a van der Waals heterostructure by separating an impurity layer from a TMD monolayer with an hBN spacer (Fig.~\ref{tmd}), allowing $E_L$ to be tuned across $E_T$ via the spacer thickness independently of the carrier density. A similar competition between spatial trapping and fermionic dressing occurs in moir\'e superlattices, where localized moir\'e excitons hybridize with itinerant Fermi polarons or form trapped trion states as the doping is varied \cite{Shimazaki_Nature2020,Baek_NatNanotechnol2021,Brotons-Gisbert_PRX2021}.


\begin{acknowledgments}

We thank Eugene Demler, Maurice Beringuier, and Nicolai Vollbrecht for inspiring discussions. M.I.B and F.P. acknowledge support by the Deutsche Forschungsgemeinschaft (DFG, German Research Foundation) for financial support via CRC-TRR 288-422213477 (Project No. B09). R.S. acknowledges funding by the DFG (German Research Foundation) – Project-ID 273811115 – SFB 1225 ISOQUANT, and under Germany's Excellence Strategy EXC 2181/1 - 390900948 (the Heidelberg STRUCTURES Excellence Cluster), as well as support within the DFG scientific network `A(E)MP - Appearance of the Effective Mass in Polaron Models' (Grant No. 569490025). 
 
\end{acknowledgments}

 \appendix

\onecolumngrid

\section{Low-Density Estimates of the Pole Positions}
\label{app:poles}

In the low-density regime, $\varepsilon_F/E_T \ll 1$, the bare disorder $T$-matrix in Eq.~(\ref{tmatrixdis}) is independent of carrier density, while the bare interaction self-energy reduces to $\Sigma^0_{\mathrm{int}}(\omega,\mathbf{p}) = n_F T_{\mathrm{int}}(\omega,\mathbf{p})$ with the vacuum two-body $T$-matrix
\begin{align}
    T_{\mathrm{int}}(\omega,\mathbf{p}) &\simeq -\frac{2\pi}{\alpha m_e} \left[ \log\left(\frac{-\omega+\alpha\epsilon_{\mathbf{p}}^{X}}{E_T}\right) \right]^{-1}.
\end{align}
Evaluating the dressed $T$-matrices in Eqs.~(\ref{T_int_dressed}) and (\ref{T_dis_dressed}) at zero momentum, $\mathcal{T}^{-1} = T^{-1} - I$, and rescaling the integration variables via $\xi = \epsilon_{\mathbf{l}'}^X / E_T$ and $\xi = \epsilon_{\mathbf{k}}^e / (\alpha E_L)$, both loop integrals take the form
\begin{align}
    I_{\mathrm{dis}}(\omega) = \frac{m_X}{2\pi} J\!\left(\frac{\omega}{E_T}, \frac{\varepsilon_F}{\alpha E_T}\right),
    \qquad
    I_{\mathrm{int}}(\omega,0) = \frac{\alpha m_e}{2\pi} J\!\left(\frac{\omega}{E_L}, \frac{\varepsilon_D}{E_L}\right),
\end{align}
where, for $\nu < 0$ and $\varepsilon \ll 1$,
\begin{align}
    J(\nu,\varepsilon) = -\varepsilon \int_0^\infty \frac{d\xi}{(\xi-\nu)\left[(\xi-\nu)\log(\alpha\xi-\nu)-\varepsilon\right]}.
    \label{I_dimensionless}
\end{align}
Inserting these into Eqs.~(\ref{approx_zetap}) and (\ref{approx_chiqp}) gives the low-density self-energies Eqs.~(\ref{Sigma_dis_lowdensity}) and (\ref{Sigma_int_lowdensity}). The integrand of $J$ is resonant where $\log(\alpha\xi-\nu)$ vanishes, at $\xi_+\simeq(1+\nu)/\alpha$. This zero lies inside the integration range only for $-1<\nu<0$, so $J$ has a resonant (complex) part for $\nu\in(-1,0)$ but is real and $O(\varepsilon)$ for $\nu<-1$.

\emph{$\gamma$ pole.}
Near $\omega=-E_L+\delta\omega$ we have $\log(-\omega/E_L)\simeq-\delta\omega/E_L$. To first order in $\varepsilon_F$, $J\simeq\varepsilon_F f(E_L/E_T)/E_L$ with
\begin{align}
    f(y) = -y\,\mathrm{P}\!\int_y^\infty \frac{du}{(u-s)^2\log u},
    \qquad s=(1-\alpha)y,
    \label{f_definition}
\end{align}
so that $\Sigma_{\mathrm{dis}}\simeq-\varepsilon_D E_L/(\varepsilon_F f-\delta\omega)$. Since $\Sigma_{\mathrm{int}}$ is smooth and $O(\varepsilon_F)$ here, it only enters the pole condition $\omega=\Sigma_{\mathrm{dis}}+\Sigma_{\mathrm{int}}$ at second order, and to leading order
\begin{align}
    \omega_\gamma(\varepsilon_F) \simeq -E_L - \varepsilon_D + \varepsilon_F f(E_L/E_T).
    \label{gamma_pole_corrected}
\end{align}
For $E_L>E_T$ the integral has no resonance, $f<0$ is real and the pole is sharp. 

\emph{$\tau$ pole.}
The attractive polaron pole is determined by $\Sigma_{\mathrm{int}}$ near $\omega=-E_T$. The leading density dependence comes from Pauli blocking, i.e., the restriction $|\mathbf k|>k_F$ in Eq.~(\ref{T_int}). The excluded states $|\mathbf k|<k_F$ add $\varepsilon_F/(\alpha E_T)$ to the logarithm,
\begin{align}
    T_{\mathrm{int}}(\omega+\epsilon^e_{\mathbf q},\mathbf q)^{-1} \simeq -\frac{\alpha m_e}{2\pi}\left[\log\frac{-\omega-\alpha\epsilon^e_{\mathbf q}}{E_T} + \frac{\varepsilon_F}{\alpha E_T}\right].
\end{align}
Writing $\epsilon^e_{\mathbf q}=t\,\varepsilon_F$ with $t$ uniformly distributed in $[0,1]$, $\bar\omega=-\omega/E_T$ and $\bar\varepsilon=\varepsilon_F/E_T$, the pole condition $\omega=\Sigma_{\mathrm{int}}$ becomes $\bar\omega=(\bar\varepsilon/\alpha)\int_0^1dt\,[\log(\bar\omega-\alpha t\bar\varepsilon)+b]^{-1}$ with $b=\bar\varepsilon/[\alpha\bar\omega+(1-\alpha)\bar\varepsilon]$ from the blocking term. The integral is an exponential integral, so that
\begin{align}
    \omega_\tau(\varepsilon_F)&=-E_T \bar\omega,
    \qquad
    \bar\omega=\frac{e^{-b}}{\alpha^2}\Big[\mathrm{Ei}\big(\log \bar\omega+b\big)-\mathrm{Ei}\big(\log(\bar\omega-\alpha\bar\varepsilon)+b\big)\Big],
    \label{tau_pole_resummed}
\end{align}
which is solved numerically starting from $\bar\omega=1$. For small $\varepsilon_F$ it reduces to the linearized $\omega_\tau$ of the main text.

\emph{$\beta$ pole.}
A third solution appears close below the $\tau$ pole, where the resonance of $J$ near $\nu\simeq-1$ nearly cancels the logarithm in the denominator of Eq.~(\ref{Sigma_dis_lowdensity}). Keeping the leading logarithm near the resonance,
\begin{align}
    \operatorname{Re} J(\nu,\varepsilon) \simeq \frac{\alpha\varepsilon}{[1 + (1-\alpha)\nu]^2} \log\left|\xi_+(\nu,\varepsilon)\right|,
    \qquad
    \xi_+ \simeq \frac{1+\nu}{\alpha} + \frac{\varepsilon}{1 + (1-\alpha)\nu}.
    \label{I_asymptotic}
\end{align}
Here $1+(1-\alpha)\nu\simeq\alpha$, and when defining $x$ through $\xi_+\equiv e^{-x}$ we obtain $\operatorname{Re}J\simeq-\varepsilon_F x/(\alpha^2E_T)$. Approximating $\omega-\Sigma_{\mathrm{int}}\simeq-E_T$ in $\omega-\Sigma_{\mathrm{int}}=\Sigma_{\mathrm{dis}}$ yields $\log(E_T/E_L)+\operatorname{Re}J\simeq\varepsilon_D/E_T$, i.e.,
\begin{align}
    x \simeq \frac{\alpha^2}{\varepsilon_F}\left[E_T\log\frac{E_T}{E_L}-\varepsilon_D\right].
    \label{x_beta}
\end{align}
The offset of the pole from the $\tau$ pole is proportional to $\alpha E_T\xi_+=\alpha E_T e^{-x}$. The logarithmic approximation fixes neither the prefactor nor the sign; comparison with the numerical solution of Eqs.~(\ref{approx_zetap}) and (\ref{approx_chiqp}) gives a prefactor $1/2$ and a negative sign, $\omega_\beta\simeq\omega_\tau-\tfrac{\alpha E_T}{2}e^{-x}$, with $\omega_\tau$ from Eq.~(\ref{tau_pole_resummed}). For $\varepsilon_F\to0$ the splitting saturates at the disorder shift of the trion level, $E_T|\operatorname{Re}J(-E_T/E_L,\varepsilon_D/E_L)|$, which this expression neglects.

\twocolumngrid

 \bibliography{bibli}

\end{document}